\documentclass[11pt]{article}

\usepackage[margin=1.1in]{geometry}
\usepackage[T1]{fontenc}
\usepackage{lmodern}
\usepackage{amsmath,amssymb,amsthm}
\usepackage[nopatch=footnote]{microtype}
\usepackage{booktabs}
\usepackage{xcolor}
\usepackage[round]{natbib}
\usepackage[colorlinks=true,linkcolor=blue!70!black,citecolor=blue!70!black,urlcolor=blue!70!black]{hyperref}

\newtheoremstyle{airy}%
  {10pt plus 2pt minus 2pt}
  {10pt plus 2pt minus 2pt}
  {\itshape}
  {}
  {\bfseries}
  {.}
  {.5em}
  {}
\theoremstyle{airy}
\newtheorem{theorem}{Theorem}
\newtheorem{proposition}{Proposition}
\newtheorem{lemma}{Lemma}

\newcommand{\PP}{\mathbb{P}}
\newcommand{\EE}{\mathbb{E}}
\newcommand{\ind}{\mathbf{1}}
\newcommand{\st}{\le_{\mathrm{st}}}

\newenvironment{keywords}{\par\medskip\noindent\textbf{Keywords:}\ }{\par\bigskip}

\title{How many observations does a confidence interval need?}
\author{Even He\thanks{Email: \texttt{heyiwen5@gmail.com}}\\[4pt]
\small Inner Mongolia University of Technology}
\date{}

\begin{document}
\maketitle

\begin{abstract}
One observation from a normal population with unknown variance gives a bounded confidence interval for the mean at any level, a finite sample is enough for an arbitrary median, and no sample size is ever enough for an arbitrary mean. We show that one quantity controls all such thresholds: the breakdown point of the parameter, the smallest fraction of the population that must be moved to send the parameter to infinity. Because a finite sample cannot rule out an unobserved fraction of that size, the sample size and breakdown point determine the exact upper bound on uniform coverage for locally bounded confidence regions. For every location parameter, the sample range has the best guarantee among bounded translation-equivariant regions; below the threshold, every valid equivariant region is unbounded with positive probability under every distribution, proving a conjecture for the median. Measured in observations, finite variance and unimodality are worth nothing for the mean, symmetry matches the median, and bounds on higher moments give exact thresholds. For kurtosis up to nine, the value for the exponential distribution, Student's interval can be made valid at the 95\% level by a larger critical value if and only if there are at least 32 observations.
\end{abstract}


\section{Introduction}\label{sec:intro}

One observation can be enough for a confidence interval. If $X$ comes from a normal population with unknown mean and variance, the interval from $-9.68|X|$ to $9.68|X|$ contains the mean with probability at least 0.95. For the median of an arbitrary population six observations are enough, because the interval from the smallest to the largest of them contains the median with probability at least $1-2^{-5}$, or nearly 0.97. For the mean of an arbitrary population no number of observations is enough. If an interval is valid, that is, if it contains the mean with probability at least 0.95 whatever the population, then it is unbounded with probability at least 0.95, again whatever the population \citep{bahadur1956}.

These facts have different proofs in the literature. We show that they have one cause, and that it is a property of the parameter. The breakdown point $\varepsilon$ of a parameter is the fraction of the population that must be moved to send the parameter to infinity \citep{hampel1971}. It is zero for the mean, $1/10$ for the 10\% trimmed mean and $1/2$ for the median. For a normal mean it is one, because the population cannot stay normal unless all of it moves with the mean.

The breakdown point matters because a sample may miss a part of the population. If an event has not occurred in $n$ observations, its probability may still reach about $3/n$ at the 95\% level. This is the rule of three \citep{hanley1983}. If a part of the population of this size can send the parameter to infinity, no bounded interval is valid. If it cannot, there is a valid bounded interval. A 95\% confidence interval therefore needs about $3/\varepsilon$ observations, or one if $\varepsilon=1$.

For a location parameter, such as the mean, the median or a trimmed mean, more can be said. The interval from the smallest to the largest of $n$ observations contains the parameter with probability at least
\begin{equation}\label{eq:guarantee}
 1-(1-\varepsilon)^n-\varepsilon^n,
\end{equation}
whatever the population. Here $(1-\varepsilon)^n$ is the probability that a sample misses a given fraction $\varepsilon$ of the population, and $\varepsilon^n$ the probability that it contains nothing else. No bounded interval that moves with the data, in the sense of translation equivariance, has a better guarantee.

Samples in which all observations are equal show why. Take the median and five observations, for which~\eqref{eq:guarantee} is 0.9375. Suppose that a bounded interval moves with the data and lies between $-B$ and $B$ if all observations are zero. The median is zero for a population with probability 0.49 at $-B-1$, 0.02 at zero and 0.49 at $B+1$. If all five observations equal $B+1$, the interval lies between 1 and $2B+1$ and misses the median. If all equal $-B-1$, it misses the median on the other side. One of the two happens with probability $2(0.49)^5>0.056$, and the interval is not valid at the 95\% level. This is true for every $B$, so that a longer interval does not help.

If~\eqref{eq:guarantee} is below the nominal level, every valid interval that moves with the data is sometimes unbounded, whatever the population. The 10\% trimmed mean, for example, needs 29 observations at the 95\% level. With 20 observations every such interval is unbounded with probability at least 0.58, and the whole line with probability at least 0.17, even for normal data.

The principle holds for any parameter and any family of populations, provided the confidence region stays in a bounded set whenever the observations do. It shows what an assumption is worth, measured in observations. For the mean, finite variance is worth nothing, and so is unimodality. Symmetry makes the mean as easy as the median. If the kurtosis is at most $\kappa$, about $3(\kappa+3/2)$ observations are needed at the 95\% level. With the 30 observations of a well-known rule, no bounded interval is valid for all populations with kurtosis up to nine, the value for the exponential distribution. With 32, the $t$-interval itself is valid if its critical value is large enough.

The two extremes have a long history. For $\varepsilon=0$, results like that of \citet{bahadur1956} are known for ratios of parameters \citep{gleser1987,koschat1987} and for nearly unidentified parameters \citep{dufour1997,bertanha2020}. For $\varepsilon=1$, confidence intervals from a single observation go back to \citet{abbott1962} and were studied by \citet{edelman1990}, \citet{wall2001} and \citet{portnoy2019}. Between the extremes we are aware of non-existence results only for the median. \citet{paul2026}, who discuss earlier work of \citet{lanke1974}, conjectured that no locally bounded interval that moves with the data is valid for the median if~\eqref{eq:guarantee}, with $\varepsilon=1/2$, is below the nominal level. Theorem~\ref{thm:location} proves this conjecture, extends it to every location parameter and shows how often the interval must be unbounded. In concurrent work, \citet{zinovev2026} independently proved the conjecture for non-randomized intervals. \citet{kuchibhotla2023} characterized the parameters that allow uniformly valid inference by the existence of a suitable estimator. The breakdown point is found without an estimator, and it gives the number of observations. \citet{hammouda2026} studied how long valid intervals for the mean must be.

\section{Location parameters}\label{sec:location}

Let $X_1,\ldots,X_n$ be independent observations from a population $F$ on $\mathbb{R}$, with ordered values $X_{(1)}\le\cdots\le X_{(n)}$. We assume that $F$ has bounded support, but not that bounds are known. All parameters below are then defined, and the negative results are all the stronger. We write $T(F)$ or $T(X)$ for the value of the parameter $T$ when $X\sim F$. Following \citet{bickel1975}, we call $T$ a location parameter if
\begin{enumerate}
\item[(a)] $T(X)\le T(Y)$ whenever $X$ is stochastically smaller than $Y$, written $X\st Y$;
\item[(b)] $T(aX+b)=aT(X)+b$ for all $a>0$ and all $b\in\mathbb{R}$;
\item[(c)] $T(-X)=-T(X)$.
\end{enumerate}
Examples are the mean, the trimmed means, the median, taken as the midpoint if it is not unique, and the median of $(X_1+X_2)/2$, which is estimated by the method of \citet{hodges1963}.

The breakdown point $\varepsilon$ of $T$ is the supremum of all $\lambda\in[0,1)$ such that $T$ is bounded on the set of populations with $\PP(|X|\le1)\ge1-\lambda$. In such a population a fraction $\lambda$ may lie anywhere. By (b), the interval $[-1,1]$ can be replaced by any other bounded interval. The breakdown point can be found from populations with only two values, and it can also be seen within each population as the fraction guaranteed to lie on each side of the parameter.

\begin{proposition}\label{prop:sides}
Let $T$ be a location parameter with breakdown point $\varepsilon$, and let $u_\lambda=T(J_\lambda)$, where $J_\lambda\sim\mathrm{Bernoulli}(\lambda)$ satisfies $\PP(J_\lambda=1)=\lambda$ and $\PP(J_\lambda=0)=1-\lambda$. Then $u_\lambda=0$ if $\lambda<\varepsilon$, $u_\lambda>0$ if $\lambda>\varepsilon$, and
\begin{equation}\label{eq:sides}
 \varepsilon=\inf_F\PP_F\{X\le T(F)\}=\inf_F\PP_F\{X\ge T(F)\}\le\frac{1}{2}.
\end{equation}
\end{proposition}

\begin{proof}
We first characterize $\varepsilon$ through $u_\lambda$. By (a)--(c), $0\le u_\lambda\le 1$, $\lambda\mapsto u_\lambda$ is non-decreasing, and
\[
 u_{1-\lambda}=T(1-J_\lambda)=1-T(J_\lambda)=1-u_\lambda,
\]
so that $u_{1/2}=1/2$.
\begin{itemize}
\item If $u_\lambda>0$, then $\PP(KJ_\lambda=0)=1-\lambda$ for all $K>0$, while $T(KJ_\lambda)=Ku_\lambda\to\infty$ as $K\to\infty$; hence $\varepsilon\le\lambda$.
\item If $u_\lambda=0$, take any $X$ with $\PP(|X|\le1)\ge1-\lambda$ and $|X|\le m$ ($m>1$). Then
\[
 X\st 1+(m-1)J_\lambda,\qquad -X\st 1+(m-1)J_\lambda.
\]
By (a)--(c), $|T(X)|\le 1+(m-1)u_\lambda=1$, so $T$ is bounded on $\{F:\PP_F(|X|\le1)\ge1-\lambda\}$ and $\varepsilon\ge\lambda$.
\end{itemize}
This proves the first assertion, and $u_{1/2}=1/2>0$ gives $\varepsilon\le 1/2$.

We next prove~\eqref{eq:sides}. Fix $F$ with $X\le m$ and any $x<T(X)$, and set $\lambda=\PP(X>x)$. Then $X\st x+(m-x)J_\lambda$, so by (a) and (b),
\[
 x<T(X)\le x+(m-x)u_\lambda \implies u_\lambda>0 \implies \PP(X>x)=\lambda\ge\varepsilon.
\]
Letting $x\uparrow T(X)$ yields $\PP_F\{X\ge T(F)\}\ge\varepsilon$. Conversely, for every $\lambda>\varepsilon$ we have $u_\lambda>0$, so $\PP(J_\lambda\ge u_\lambda)=\lambda$. Letting $\lambda\downarrow\varepsilon$ gives $\inf_F\PP_F\{X\ge T(F)\}=\varepsilon$. Finally, (c) implies $\PP_F\{X\le T(F)\}=\PP\{-X\ge T(-X)\}$, which gives the first equality in~\eqref{eq:sides}.
\end{proof}

Thus at least half of every population lies on each side of the median and at least a tenth on each side of the 10\% trimmed mean, whereas the fraction above the mean can be arbitrarily small.

A confidence region $C=C(X_1,\ldots,X_n)$ is a subset of $\mathbb{R}$, which may also depend on an independent random draw. It is valid if it contains $T(F)$ with probability at least $1-\alpha$ for every population $F$. It is bounded if it lies in a finite interval, so that a half-line is unbounded. An interval that is unbounded in both directions is the whole line. A region moves with the data, or is translation equivariant, if adding a constant to all observations adds the same constant to every point of it.

\begin{theorem}\label{thm:location}
Let $T$ be a location parameter with breakdown point $\varepsilon$, and let $\alpha_n=(1-\varepsilon)^n+\varepsilon^n$.
\begin{enumerate}
\item[(i)] For every population $F$, $\PP_F\{X_{(1)}\le T(F)\le X_{(n)}\}\ge1-\alpha_n$.
\item[(ii)] Under every distribution $F$ on $\mathbb{R}$, a valid region that moves with the data satisfies
\begin{align*}
 \PP_F(C\text{ is unbounded})&\ge 1-\frac{\alpha}{\alpha_n},\\
 \PP_F(C\text{ is unbounded in both directions})&\ge 1-\frac{2\alpha}{\alpha_n}.
\end{align*}
\end{enumerate}
\end{theorem}

By~(i) the interval from the smallest to the largest observation is valid if $\alpha_n\le\alpha$. By~(ii) no bounded region that moves with the data is valid if $\alpha_n>\alpha$, and an interval must sometimes be the whole line if $\alpha_n>2\alpha$. With negative values replaced by zero, neither bound in~(ii) can be improved. The first is reached for all $F$ if $[X_{(1)},X_{(n)}]$ is used with probability $\min(1,\alpha/\alpha_n)$ and the whole line otherwise. The second is reached if one of the half-lines $[X_{(1)},\infty)$ and $(-\infty,X_{(n)}]$, chosen at random, is used with probability $\min(1,2\alpha/\alpha_n)$ and the whole line otherwise, because the chosen half-line misses $T(F)$ with probability at most $\alpha_n/2$. For the mean $\alpha_n=1$, and (ii) goes back to \citet{bahadur1956}. For the median $\alpha_n=2^{1-n}$, and (ii) proves the conjecture of \citet{paul2026}.

Table~\ref{tab:location} gives the smallest $n$ with $\alpha_n\le\alpha$. At the 95\% level it is close to $3/\varepsilon$, because $(1-\varepsilon)^n\le e^{-n\varepsilon}$ and $e^{-3}<0.05$. For the parameters in the table, (i) also holds if $F$ has unbounded support, because at least a fraction $\varepsilon$ of every population still lies on each side of them.

\begin{table}[t]
\centering
\caption{Number of observations needed for a bounded confidence interval that moves with the data}
\label{tab:location}
\vspace{4pt}
\begin{tabular}{lcccc}
\toprule
 & Breakdown & \multicolumn{3}{c}{Confidence level} \\
\cmidrule(lr){3-5}
Parameter & point & 90\% & 95\% & 99\% \\
\midrule
Mean & 0 & $\infty$ & $\infty$ & $\infty$ \\
5\% trimmed mean & 0.05 & 45 & 59 & 90 \\
10\% trimmed mean & 0.10 & 22 & 29 & 44 \\
20\% trimmed mean & 0.20 & 11 & 14 & 21 \\
Median of $(X_1+X_2)/2$ & 0.29 & 7 & 9 & 14 \\
Median & 0.50 & 5 & 6 & 8 \\
\bottomrule
\end{tabular}
\par\vspace{6pt}
\begin{minipage}{0.82\linewidth}\footnotesize
Note: The 5\% trimmed mean removes 5\% of the population at each end. The breakdown point of the median of $(X_1+X_2)/2$ is $1-2^{-1/2}$.
\end{minipage}
\end{table}

The bounds in~(ii) hold even for normal data, because the same data could have come from a population part of which is far away. They limit what the methods in use can guarantee. The interval of \citet{tukey1963} for a trimmed mean, for example, is always bounded and moves with the data. For ten observations and 20\% trimming, its coverage probability cannot be guaranteed to exceed $1-\alpha_n\approx0.893$, whatever its nominal level.

\begin{proof}[Proof of Theorem~\ref{thm:location}]
\emph{Part~(i).} Set $p=\PP_F\{X<T(F)\}$ and $q=\PP_F\{X>T(F)\}$. By Proposition~\ref{prop:sides}, $(p,q)$ satisfies $p,q\in[0,1-\varepsilon]$ and $p+q\le 1$. Because $(p,q)\mapsto p^n+q^n$ is convex and non-decreasing in each coordinate, it reaches its maximum over this set at the vertices $(1-\varepsilon,\varepsilon)$ and $(\varepsilon,1-\varepsilon)$. Hence
\[
 \PP_F\bigl\{T(F)\notin[X_{(1)},X_{(n)}]\bigr\}=p^n+q^n\le(1-\varepsilon)^n+\varepsilon^n=\alpha_n;
\]
see also Lemma~1 of \citet{kuchibhotla2024}.

\medskip
\noindent\emph{Part~(ii).} Assume first that $F$ has bounded support, $|X|\le m$, and set
\[
 a=\PP_F(\sup C<\infty),\qquad b=\PP_F(\inf C>-\infty).
\]
Fix $\lambda\in(\varepsilon,1/2)$ (or $\lambda=1/2$ if $\varepsilon=1/2$), let $J\sim\mathrm{Bernoulli}(\lambda)$ be independent of $X\sim F$, and put $u=u_\lambda\in(0,1/2]$ by Proposition~\ref{prop:sides}. Given $B>0$, choose $K>0$ with $Ku\ge B+m$, and let $F_K$ be the law of $X+KJ$. Since $KJ-m\le X+KJ\le KJ+m$ and $u\le 1/2$, properties (a) and (b) yield
\[
 B\le Ku-m\le T(F_K)\le Ku+m\le K-B.
\]
Realize an i.i.d.\ sample from $F_K$ as $X_i+KJ_i$ ($i=1,\ldots,n$) with independent $J_1,\ldots,J_n\sim\mathrm{Bernoulli}(\lambda)$, and consider the disjoint events $E_0=\{J_1=\cdots=J_n=0\}$ and $E_1=\{J_1=\cdots=J_n=1\}$:
\begin{itemize}
\item On $E_0$ (probability $(1-\lambda)^n$), the sample is $(X_1,\ldots,X_n)\sim F^{\otimes n}$, and $\sup C<B\le T(F_K)$ implies $T(F_K)\notin C$.
\item On $E_1$ (probability $\lambda^n$), the sample is $(X_1+K,\ldots,X_n+K)$; by translation equivariance the region is $K+C(X_1,\ldots,X_n)$, and $\inf C>-B$ implies $\inf(K+C)>K-B\ge T(F_K)$, so $T(F_K)\notin K+C$.
\end{itemize}
By validity of $C$,
\begin{align*}
 \alpha \ge \PP_{F_K}\{T(F_K)\notin C\}
 &\ge (1-\lambda)^n\PP_F(\sup C<B)+\lambda^n\PP_F(\inf C>-B).
\end{align*}
Applying the same argument to $F_{-K}$ (the law of $X-KJ$), where (c) gives $-K+B\le T(F_{-K})\le -B$, interchanges the two probabilities:
\[
 \alpha \ge (1-\lambda)^n\PP_F(\inf C>-B)+\lambda^n\PP_F(\sup C<B).
\]
Adding the two inequalities and letting $B\to\infty$ (by monotone convergence) and then $\lambda\downarrow\varepsilon$ gives
\[
 \alpha_n(a+b)\le 2\alpha,\qquad\text{that is,}\qquad a+b\le\frac{2\alpha}{\alpha_n}.
\]
Since $\{C\text{ is bounded}\}=\{\sup C<\infty\}\cap\{\inf C>-\infty\}$, while being bounded in at least one direction is the union $\{\sup C<\infty\}\cup\{\inf C>-\infty\}$, it follows that
\begin{align*}
 \PP_F(C\text{ is bounded})&\le\min(a,b)\le\frac{a+b}{2}\le\frac{\alpha}{\alpha_n},\\
 \PP_F(C\text{ is bounded in at least one direction})&\le a+b\le\frac{2\alpha}{\alpha_n}.
\end{align*}
Taking complements gives (ii) for bounded-support $F$. For a general distribution $F$ on $\mathbb{R}$, let $G_m(\cdot)=F(\cdot\mid |X|\le m)$. As $m\to\infty$, the product laws $G_m^{\otimes n}$ converge in total variation to $F^{\otimes n}$, so both inequalities extend to $F$.
\end{proof}

\section{Other parameters and restricted families}\label{sec:general}

The principle is not special to location parameters. Let $\mathcal{F}$ be a family of distributions on $\mathbb{R}^d$ and let $T$ be a parameter that takes values in $\mathbb{R}^k$. Write $B_M$ for the closed ball of radius $M$ about the origin. Adapting Hampel's idea to $\mathcal{F}$, we define the breakdown point $\varepsilon$ of $T$ in $\mathcal{F}$ as the supremum of all $\lambda\in[0,1)$ such that, for every $M$, $T$ is bounded on the set of all $F\in\mathcal{F}$ with $F(B_M)\ge1-\lambda$, or zero if there is no such $\lambda$. For location parameters this agrees with the definition in \S~\ref{sec:location}. In a restricted family $\varepsilon$ can exceed $1/2$, because a population may have to move almost entirely in order to remain in the family.

A region $C\subset\mathbb{R}^k$ is valid for $\mathcal{F}$ if it contains $T(F)$ with probability at least $1-\alpha$ for every $F\in\mathcal{F}$. We call it locally bounded if, for every $M$, the regions for all samples in $B_M$ lie in one bounded set. Intervals whose end-points are continuous in the data have this property.

\begin{theorem}\label{thm:general}
If $T$ has breakdown point $\varepsilon$ in $\mathcal{F}$, then
\[
 \sup_C\,\inf_{F\in\mathcal{F}}\PP_F\{T(F)\in C\}=1-(1-\varepsilon)^n,
\]
where the supremum is over all locally bounded regions $C$. If $(1-\varepsilon)^n<\alpha$, the region
\begin{equation}\label{eq:region}
 C=\bigl\{t:|t|\le h(\max_{1\le i\le n}|X_i|)\bigr\},\qquad h(M)=\sup\bigl\{|T(F)|:F\in\mathcal{F},\ F(B_M)>\alpha^{1/n}\bigr\},
\end{equation}
is locally bounded and valid, where $h(M)=0$ if there is no such $F$. The function $h$ cannot be reduced: if a valid region lies in $B_R$ for all samples in $B_M$, then $R\ge h(M)$.
\end{theorem}

\begin{proof}
\emph{Necessity and sharpness of $h$.} Suppose $C$ is valid for $\mathcal{F}$ and satisfies $C(x_1,\ldots,x_n)\subseteq B_R$ whenever $x_1,\ldots,x_n\in B_M$. For any $F\in\mathcal{F}$ with $F(B_M)>\alpha^{1/n}$,
\[
 \PP_F(X_1,\ldots,X_n\in B_M)=F(B_M)^n>\alpha\ge\PP_F\{T(F)\notin C\},
\]
so $\PP_F\{X_1,\ldots,X_n\in B_M,\ T(F)\in C\}>0$. Hence $T(F)\in B_R$, i.e., $|T(F)|\le R$. Taking the supremum over such $F$ yields $h(M)\le R$.

\medskip
\noindent\emph{Sufficiency.} Suppose $h(M)<\infty$ for every $M\ge 0$, and let $C$ be the region~\eqref{eq:region}. Because $h$ is non-decreasing, $C$ is locally bounded. Write $M_n=\max_{1\le i\le n}|X_i|$ and $G(m)=\PP_F(|X_1|\le m)=F(B_m)$. If $T(F)\notin C$, then $|T(F)|>h(M_n)$, which by definition of $h$ forces $F(B_{M_n})\le\alpha^{1/n}$, and hence $G(|X_i|)\le G(M_n)\le\alpha^{1/n}$ for every $i=1,\ldots,n$. Consequently,
\[
 \PP_F\{T(F)\notin C\}
 \le\prod_{i=1}^n\PP_F\bigl\{G(|X_i|)\le\alpha^{1/n}\bigr\}
 \le\bigl(\alpha^{1/n}\bigr)^n=\alpha.
\]

\medskip
\noindent\emph{Threshold.} Combining both parts, a valid locally bounded region of level $1-\alpha$ exists if and only if $h(M)<\infty$ for every $M\ge 0$. By definition of $\varepsilon$, this holds when $\alpha^{1/n}>1-\varepsilon$ (equivalently $1-\alpha<1-(1-\varepsilon)^n$) and fails when $\alpha^{1/n}<1-\varepsilon$ (equivalently $1-\alpha>1-(1-\varepsilon)^n$), proving the theorem.
\end{proof}

A locally bounded region of level $1-\alpha$ therefore requires $(1-\varepsilon)^n\le\alpha$. For location parameters and the families in \S~\ref{sec:assumptions} this is true of every bounded region. There a part of the population with weight $1-\lambda$, for $\lambda$ arbitrarily close to $\varepsilon$, can stay fixed while $|T|\to\infty$. All observations come from this part with probability $(1-\lambda)^n$, and a bounded region then misses $T$ with probability tending to one.

For a location parameter the bound is reached by $[\min(0,X_{(1)}),\,\max(0,X_{(n)})]$, which \citet{paul2026} use for the median. It misses the parameter only if all observations lie on the same side of it as zero. The extra coverage $\varepsilon^n$ over~\eqref{eq:guarantee} is gained because this interval does not move with the data. Since $(1-\varepsilon)^{n+1}+\varepsilon^{n+1}\le(1-\varepsilon)^n$, it saves at most one observation, and in Table~\ref{tab:location} only the numbers for the median change, to 4, 5 and 7.

The price is length. For the median, consider a closed and bounded interval that depends on the data alone and has a better guarantee than~\eqref{eq:guarantee}. If all observations equal $x$, it contains $x$, because the population may have no other value. The intervals for two such samples, with values $x$ and $y$, cannot lie on different sides of a point $t$, because both would miss the median of a population with probability $p<1/2$ at $x$ and at $y$ and $1-2p$ at $t$, and $2p^n\to2^{1-n}$ as $p\to1/2$. All these intervals therefore contain one fixed point, however far away the observations are.

The breakdown point is zero if $T$ is unbounded along a sequence of distributions in $\mathcal{F}$ that converges in distribution, because for every $\lambda>0$ some ball then has probability at least $1-\lambda$ under all members of the sequence. Examples are the mean of an arbitrary population, the ratio of two normal means \citep{koschat1987}, for which the region of \citet{fieller1954} is sometimes unbounded, and the nearly unidentified parameters of \citet{dufour1997}.

The breakdown point is one if $T$ can be large only when almost all of the population is far from the origin. For a normal population with mean $\mu$ and unknown variance, $\PP(|X|\le M)$ tends to zero as $|\mu|\to\infty$, uniformly in the variance. One observation is then enough at every level. At the 95\% level the region~\eqref{eq:region} is $|\mu|\le9.68|X|$, the interval of \S~\ref{sec:intro}. If the population is known only to be symmetric and unimodal about $\mu$, then $\PP(|X|\le M)\le M/(M+|\mu|)$ for $|\mu|>M$, with equality for a uniform distribution, and the region becomes $|\mu|\le19|X|$. Neither constant can be reduced.

\section{What an assumption is worth}\label{sec:assumptions}

Let $T$ now be the mean. The breakdown point shows how many observations the assumption that defines a family of populations is worth. Table~\ref{tab:assumptions} gives the smallest $n$ with $(1-\varepsilon)^n\le\alpha$.

\begin{table}[t]
\centering
\caption{Number of observations needed for a bounded confidence interval for the mean}
\label{tab:assumptions}
\vspace{4pt}
\begin{tabular}{lcccc}
\toprule
 & Breakdown & \multicolumn{3}{c}{Confidence level} \\
\cmidrule(lr){3-5}
Assumption on the population & point & 90\% & 95\% & 99\% \\
\midrule
None & 0 & $\infty$ & $\infty$ & $\infty$ \\
Finite variance & 0 & $\infty$ & $\infty$ & $\infty$ \\
Unimodal & 0 & $\infty$ & $\infty$ & $\infty$ \\
Kurtosis at most 9 & 0.09 & 24 & 32 & 48 \\
Kurtosis at most 3 & 0.21 & 10 & 13 & 20 \\
Symmetric & 0.50 & 4 & 5 & 7 \\
Non-negative, coefficient of variation at most 1 & 0.50 & 4 & 5 & 7 \\
Symmetric and unimodal & 1 & 1 & 1 & 1 \\
Normal & 1 & 1 & 1 & 1 \\
Variance at most a known number & 1 & 1 & 1 & 1 \\
\bottomrule
\end{tabular}
\par\vspace{6pt}
\begin{minipage}{0.86\linewidth}\footnotesize
Note: The kurtosis is the fourth central moment divided by the squared variance. For bounded kurtosis the numbers also hold for the $t$-interval with a large critical value.
\end{minipage}
\end{table}

An assumption is worth nothing if it allows an arbitrarily small part of the population to lie arbitrarily far from the rest. A population with mass $1-\lambda$ at zero and $\lambda$ at $K$ has finite variance, and a mixture of the uniform distributions on $[-1,1]$ and $[-1,K]$ with weights $1-\lambda$ and $\lambda$ is unimodal, but for every $\lambda>0$ their means tend to infinity with $K$. Neither assumption helps. If the variance has a known upper bound, one observation is enough, by Chebyshev's inequality.

Symmetry prevents a small part of the population from lying far away without an equal part on the other side. If more than half of a symmetric population lies in $[-M,M]$, so does its mean. A population with half its mass at zero and half at $K$ shows that no smaller fraction is enough. The breakdown point is $1/2$, as for the median, and five observations are enough at the 95\% level, or six if the interval has to move with the data.

A bound on a higher moment lies between these extremes. It limits how small a distant part of the population can be. Let $\mu$ be the mean, $\sigma^2$ the variance and $r>2$. If a population has mass $\lambda$ at one point and $1-\lambda$ at another, however distant, then $\EE(|X-\mu|^r)=\kappa_r(\lambda)\sigma^r$ with
\begin{equation}\label{eq:twopoint}
 \kappa_r(\lambda)=\frac{\lambda^{r-1}+(1-\lambda)^{r-1}}{\{\lambda(1-\lambda)\}^{r/2-1}}.
\end{equation}

\begin{theorem}\label{thm:moment}
Let $r>2$ and $\kappa>1$, and let $\mathcal{F}$ be the family of all distributions on $\mathbb{R}$ with $\EE(|X-\mu|^r)\le\kappa\sigma^r<\infty$.
\begin{enumerate}
\item[(i)] The breakdown point of the mean in $\mathcal{F}$ is the unique solution $\varepsilon\in(0,1/2)$ of $\kappa_r(\varepsilon)=\kappa$.
\item[(ii)] Under every distribution $F$ on $\mathbb{R}$, a region $C$ valid for $\mathcal{F}$ satisfies
\begin{align*}
 \PP_F(C\text{ is unbounded})&\ge 1-\frac{\alpha}{(1-\varepsilon)^n},\\
 \PP_F(C\text{ is unbounded in both directions})&\ge 1-\frac{2\alpha}{(1-\varepsilon)^n}.
\end{align*}
\item[(iii)] Let $\bar X$ be the mean and $S^2$ the variance of a sample of size $n\ge2$. The $t$-interval $I_t=[\bar X-tS/n^{1/2},\,\bar X+tS/n^{1/2}]$ is valid for $\mathcal{F}$ for all large $t$ if $(1-\varepsilon)^n+\varepsilon^n<\alpha$, and for no $t$ if $(1-\varepsilon)^n+\varepsilon^n>\alpha$.
\end{enumerate}
\end{theorem}

The proof is in Appendix~\ref{app:proof}. One fact explains both~(i) and~(iii). If a population with $\sigma>0$ gives probability $1-\lambda\ge1/2$ to a single value, then $\EE(|X-\mu|^r)\ge\kappa_r(\lambda)\sigma^r$, with equality if there is only one other value. A fraction $1-\lambda$ of the population that stays near the origin is like a single value if the mean is far away, which gives~(i). The $t$-interval misses the mean for every $t$ only if all observations are equal, when it is a single point. If $\sigma>0$, no value has a probability above $1-\varepsilon$, and this happens with probability at most $(1-\varepsilon)^n+\varepsilon^n$. For two values with probabilities $1-\varepsilon$ and $\varepsilon$ it happens with exactly this probability, which gives~(iii). \citet{hendriks2006} noted this obstacle for a population with two equally likely values.

For $r=4$ the bound is on the kurtosis, and $\varepsilon(1-\varepsilon)=1/(\kappa+3)$. The number of observations needed at the 95\% level is then close to $3(\kappa+3/2)$. A normal population needs one observation, but if only its kurtosis is known, 13 are needed. For $\kappa=9$, the kurtosis of the exponential distribution, the number is 32. For $\kappa=114$, that of a log-normal distribution with unit variance on the logarithmic scale, it is 346. In general the number is close to $3\kappa^{2/(r-2)}$ for large $\kappa$. For $2<r\le3$, mean estimators with sub-Gaussian errors at all levels up to 95\% need a sample size of this order \citep{devroye2016}. For fixed $\kappa$ it tends to infinity as $r$ decreases to 2, the case of finite variance in Table~\ref{tab:assumptions}.

According to a well-known rule, the usual interval for the mean can be trusted if there are at least 30 observations. \citet{hesterberg2008} pointed out that for exponential data the $t$-interval needs more than 5000 observations before its error probability on each side is within 10\% of the nominal value. Theorem~\ref{thm:moment} shows that the rule cannot be saved by a better interval. With 30 observations, every interval that is valid for all populations with kurtosis up to nine is unbounded with probability at least 0.10, even for normal data. With 20 observations it is unbounded with probability at least 0.65, and the whole line with probability at least 0.31.

With 32 observations the interval $|\mu|\le2.57\max_i|X_i|$ is valid for these populations, and with 50 the factor falls to 1.1. The $t$-interval can also be made valid with 32 observations, but its critical value must be larger than 10, instead of 2.04. Both statements are proved in Appendix~\ref{app:constants}. \citet{derumigny2025} gave explicit critical values that approach the usual one as $n\to\infty$; in small samples their interval is the whole line.

The same population can satisfy assumptions of very different worth. If the observations are non-negative with coefficient of variation $\sigma/\mu\le c$, then $\PP(X\le M)\le c^2/\{c^2+(1-M/\mu)^2\}$ for $\mu>M$ by the one-sided Chebyshev inequality, with equality for a population with two values. This bound decreases to $c^2/(1+c^2)$ as $\mu\to\infty$. The breakdown point is therefore $1/(1+c^2)$, and about $3(c^2+1/2)$ observations are needed at the 95\% level. For the exponential distribution $c=1$ and five observations are enough, against 32 under bounded kurtosis alone. With five observations the region~\eqref{eq:region} is $\mu\le b\max_iX_i$ with $b\approx10.6$, and by Theorem~\ref{thm:general} no smaller $b$ is enough.

If there are fewer observations than the breakdown point requires, so that $(1-\varepsilon)^n>\alpha$, a locally bounded interval is valid only under a stronger assumption on the population. This assumption must rule out a distant part of the population that the sample may have missed. The data cannot support it, and it should therefore be stated with the interval.

\appendix
\numberwithin{equation}{section}
\numberwithin{lemma}{section}
\renewcommand{\theHequation}{\thesection.\arabic{equation}}
\renewcommand{\theHlemma}{\thesection.\arabic{lemma}}

\section{Proof of Theorem~\ref{thm:moment}}\label{app:proof}

First note that $\varepsilon$ is well defined. Setting $\lambda=(1+e^x)^{-1}$ ($x\ge 0$) gives $\lambda(1-\lambda)=\{2\cosh(x/2)\}^{-2}$, so~\eqref{eq:twopoint} becomes
\[
 \kappa_r(\lambda)=\frac{\cosh\{(r-1)x/2\}}{\cosh(x/2)}.
\]
Because $r>2$, $\kappa_r(\lambda)$ decreases strictly from $\infty$ to $1$ on $(0,1/2]$, so $\kappa_r(\varepsilon)=\kappa$ has a unique solution $\varepsilon\in(0,1/2)$ for every $\kappa>1$.

\subsection{An event-moment inequality}\label{app:lemma}

\begin{lemma}\label{lem:event}
Let $Z$ satisfy $\EE(Z)=0$ and $\EE(Z^2)=1$. Let $A$ be an event with probability $p\in[1/2,1)$, and set $q=1-p$, $z=\EE(Z\mid A)$ and $w=\EE(Z^2\mid A)$. Then
\begin{equation}\label{eq:event}
 p^2z^2\le q(1-pw),\qquad \EE(|Z|^r)\ge g_p(w):=pw^{r/2}+q^{1-r/2}(1-pw)^{r/2}.
\end{equation}
The function $g_p$ is strictly decreasing on $[0,1]$, with $g_p(q/p)=\kappa_r(q)$ and $g_p(1)=1$. In particular, if $Z$ is constant on $A$, then $\EE(|Z|^r)\ge\kappa_r(q)$.
\end{lemma}

\begin{proof}
Because $\EE(Z)=0$ and $\EE(Z^2)=1$, we have $\EE(Z\ind_{A^c})=-pz$ and $\EE(Z^2\ind_{A^c})=1-pw$. By the Cauchy--Schwarz inequality,
\[
 p^2z^2=\bigl\{\EE(Z\ind_{A^c})\bigr\}^2\le \PP(A^c)\,\EE(Z^2\ind_{A^c})=q(1-pw).
\]
Since $u\mapsto u^{r/2}$ is convex for $r>2$, Jensen's inequality conditional on $A$ and $A^c$ gives
\begin{align*}
 \EE(|Z|^r)
 &=p\,\EE(|Z|^r\mid A)+q\,\EE(|Z|^r\mid A^c)\\
 &\ge p\,\bigl\{\EE(Z^2\mid A)\bigr\}^{r/2}+q\,\bigl\{\EE(Z^2\mid A^c)\bigr\}^{r/2}
 =pw^{r/2}+q\left(\frac{1-pw}{q}\right)^{r/2}=g_p(w).
\end{align*}
For $0\le w<1$, we have $(1-pw)/q>1>w$ and therefore
\[
 g_p'(w)=\frac{rp}{2}\left\{w^{r/2-1}-\left(\frac{1-pw}{q}\right)^{r/2-1}\right\}<0.
\]
Using $p+q=1$ gives $g_p(q/p)=\kappa_r(q)$ and $g_p(1)=1$. Finally, if $Z$ is constant on $A$, then $w=z^2$, so the first inequality in~\eqref{eq:event} implies $p^2w\le q(1-pw)$, i.e., $w\le q/p\le 1$. By monotonicity of $g_p$, $\EE(|Z|^r)\ge g_p(w)\ge g_p(q/p)=\kappa_r(q)$.
\end{proof}

\subsection{Proof of parts (i) and (ii)}\label{app:moment12}

\begin{proof}[Proof of Theorem~\ref{thm:moment}(i) and (ii)]
\emph{Part~(i), lower bound.} Fix $0<\lambda<\varepsilon$ and $M\ge 0$, and let $X\sim F\in\mathcal{F}$ satisfy $\PP(|X|\le M)\ge 1-\lambda$. If $\sigma=0$, then $|\mu|\le M$. Assume $\sigma>0$, write $X=\mu+\sigma Z$, set $p=1-\lambda$ and $q=\lambda$, and choose an event $A\subseteq\{|X|\le M\}$ with $\PP(A)=p$ (using an independent uniform draw if necessary). Since $g_p(q/p)=\kappa_r(\lambda)>\kappa>1=g_p(1)$, Lemma~\ref{lem:event} yields a unique $w_0\in(q/p,1)$ solving $g_p(w_0)=\kappa$. Moreover $g_p(w)\le\EE(|Z|^r)\le\kappa=g_p(w_0)$, so $w\ge w_0$. With $z=\EE(Z\mid A)$ and $w=\EE(Z^2\mid A)$,
\begin{align*}
 M^2 \ge \EE(X^2\mid A)
 &= \mu^2+2\mu\sigma z+\sigma^2 w\\
 &\ge \mu^2\left(1-\frac{z^2}{w}\right) && \text{(minimizing over $\sigma$)}\\
 &\ge \mu^2\,\frac{pw-q}{p^2w} && \text{(by~\eqref{eq:event})}\\
 &\ge \mu^2\,\frac{pw_0-q}{p^2w_0} && \text{(since $w\mapsto(pw-q)/(p^2w)$ increases).}
\end{align*}
Because $pw_0>q$, rearranging yields
\begin{equation}\label{eq:explicit}
 |\mu|\le p\left(\frac{w_0}{pw_0-q}\right)^{1/2}M.
\end{equation}
The multiplier depends only on $(\lambda,\kappa,r)$ and exceeds $1$. Hence $|\mu|$ is bounded on $\{F\in\mathcal{F}:F(B_M)\ge 1-\lambda\}$, so the breakdown point is at least $\varepsilon$.

\medskip
\noindent\emph{Part~(i), upper bound.} Fix $\lambda\in(\varepsilon,1/2)$ and any distribution $F$ with bounded support, say $|X|\le m$. Let $J\sim\mathrm{Bernoulli}(\lambda)$ be independent of $X\sim F$, and let $F_K$ be the law of $X_K=X+KJ$. As $|K|\to\infty$,
\[
 \mu(F_K)=\EE(X)+K\lambda\to\pm\infty,\qquad
 \frac{\EE(|X_K-\mu(F_K)|^r)}{\{\mathrm{var}(X_K)\}^{r/2}}
 \longrightarrow \frac{\EE(|J-\lambda|^r)}{\{\mathrm{var}(J)\}^{r/2}}=\kappa_r(\lambda)<\kappa.
\]
Hence $F_K\in\mathcal{F}$ for all sufficiently large $|K|$, while $F_K(B_m)\ge 1-\lambda$ and $|\mu(F_K)|\to\infty$. The breakdown point is therefore at most $\varepsilon$, proving~(i).

\medskip
\noindent\emph{Part~(ii).} Let $C$ be valid for $\mathcal{F}$, and first assume $F$ has bounded support. Fix $\lambda\in(\varepsilon,1/2)$ and $B>0$, and choose $K>0$ large enough that $F_K\in\mathcal{F}$ and $\mu(F_K)\ge B$. Realizing an i.i.d.\ sample from $F_K$ as $X_i+KJ_i$, the event $\{J_1=\cdots=J_n=0\}$ has probability $(1-\lambda)^n$ and yields a sample from $F$, on which $\sup C<B$ implies $\mu(F_K)\notin C$. Thus
\[
 \alpha\ge\PP_{F_K}\{\mu(F_K)\notin C\}\ge(1-\lambda)^n\PP_F(\sup C<B).
\]
Letting $B\to\infty$ and $\lambda\downarrow\varepsilon$ gives $a:=\PP_F(\sup C<\infty)\le\alpha/(1-\varepsilon)^n$. Taking $K\to-\infty$ symmetrically gives $b:=\PP_F(\inf C>-\infty)\le\alpha/(1-\varepsilon)^n$. Consequently,
\begin{align*}
 \PP_F(C\text{ is bounded})&\le\min(a,b)\le\frac{\alpha}{(1-\varepsilon)^n},\\
 \PP_F(C\text{ is bounded in at least one direction})&\le a+b\le\frac{2\alpha}{(1-\varepsilon)^n}.
\end{align*}
Taking complements establishes~(ii) for bounded-support $F$; the extension to an arbitrary $F$ on $\mathbb{R}$ follows by total-variation truncation $G_m(\cdot)=F(\cdot\mid |X|\le m)$, exactly as in Theorem~\ref{thm:location}.
\end{proof}

\subsection{Proof of part (iii)}\label{app:moment3}

\begin{proof}[Proof of Theorem~\ref{thm:moment}(iii)]
\emph{Impossibility.} Suppose $(1-\varepsilon)^n+\varepsilon^n>\alpha$, and consider the two-point law $F_*=(1-\varepsilon)\delta_0+\varepsilon\delta_1$, where $\delta_x$ denotes the unit mass at $x$. Since $\kappa_r(\varepsilon)=\kappa$, we have $F_*\in\mathcal{F}$ with mean $\mu_*=\varepsilon\in(0,1/2)$. On the event $\{X_1=\cdots=X_n\}$, we have $S=0$ and $I_t=\{X_1\}\subset\{0,1\}$, which misses $\varepsilon$ for every $t\ge 0$. Thus
\[
 \PP_{F_*}(\varepsilon\notin I_t)\ge\PP_{F_*}(X_1=\cdots=X_n)=(1-\varepsilon)^n+\varepsilon^n>\alpha\qquad(t\ge 0).
\]

\medskip
\noindent\emph{Validity for large $t$.} Suppose now that $(1-\varepsilon)^n+\varepsilon^n<\alpha$, and define the standardized class
\[
 \mathcal{Z}=\bigl\{Q:\EE_Q(Z)=0,\ \EE_Q(Z^2)=1,\ \EE_Q(|Z|^r)\le\kappa\bigr\}.
\]
For any $F\in\mathcal{F}$, if $\sigma=0$ then $\PP_F(\mu\in I_t)=1$; if $\sigma>0$, standardizing $Z_i=(X_i-\mu)/\sigma\sim Q\in\mathcal{Z}$ yields
\[
 \PP_F(\mu\notin I_t)=\PP_Q\bigl(|\bar Z|>tS_Z/n^{1/2}\bigr)\le\PP_Q(D_t),\qquad
 D_t:=\bigl\{|\bar Z|\ge tS_Z/n^{1/2}\bigr\},
\]
where $\bar Z$ and $S_Z$ are the sample mean and standard deviation of $Z_1,\ldots,Z_n$. We prove in three steps that
\[
 \lim_{t\to\infty}\sup_{Q\in\mathcal{Z}}\PP_Q(D_t)\le(1-\varepsilon)^n+\varepsilon^n.
\]

\medskip
\noindent\emph{Atom-mass bound.} Let $Q\in\mathcal{Z}$ and let $p_1\ge p_2\ge\cdots$ be its positive atom probabilities (empty if $Q$ is continuous). If $p_1\ge 1/2$, then $p_1<1$ (as $\EE_Q(Z^2)=1$) and Lemma~\ref{lem:event} applied to the atom gives $\kappa_r(1-p_1)\le\kappa=\kappa_r(\varepsilon)$, hence $p_1\le 1-\varepsilon$. Because $p\mapsto p^n+(1-p)^n$ increases on $[1/2,1]$,
\begin{equation}\label{eq:equal}
 \PP_Q(Z_1=\cdots=Z_n)=\sum_{j\ge 1}p_j^n\le
 \begin{cases}
  p_1^{n-1}\sum_{j\ge 1}p_j\le 2^{1-n}\le(1-\varepsilon)^n+\varepsilon^n, & p_1\le 1/2,\\[4pt]
  p_1^n+(1-p_1)^n\le(1-\varepsilon)^n+\varepsilon^n, & p_1>1/2,
 \end{cases}
\end{equation}
using $\sum_{j\ge 2}p_j^n\le(\sum_{j\ge 2}p_j)^n\le(1-p_1)^n$ in the second line.

\medskip
\noindent\emph{Weak compactness of $\mathcal{Z}$.} For every $Q\in\mathcal{Z}$, Markov's inequality gives
\[
 \PP_Q(|Z|>M)\le M^{-2}\qquad(M>0),
\]
so $\mathcal{Z}$ is tight. If $Q_m\in\mathcal{Z}$ converges weakly to $Q$, then $\sup_m\EE_{Q_m}(|Z|^r)\le\kappa$ with $r>2$ implies uniform integrability of both $Z$ and $Z^2$, so
\[
 \EE_Q(Z)=0,\qquad \EE_Q(Z^2)=1,\qquad \EE_Q(|Z|^r)\le\liminf_{m\to\infty}\EE_{Q_m}(|Z|^r)\le\kappa,
\]
where the last inequality follows from Fatou's lemma. Hence $Q\in\mathcal{Z}$, and $\mathcal{Z}$ is compact for weak convergence.

\medskip
\noindent\emph{Uniform limit.} Each set $D_t\subset\mathbb{R}^n$ is closed, and $D_t\downarrow D_\infty:=\{Z_1=\cdots=Z_n\}$ as $t\to\infty$ (when $S_Z>0$, $|\bar Z|<tS_Z/n^{1/2}$ for large $t$; when $S_Z=0$, $|\bar Z|\ge 0=tS_Z/n^{1/2}$ for all $t$). By the portmanteau theorem and weak continuity of $Q\mapsto Q^{\otimes n}$, the map $Q\mapsto\PP_Q(D_t)$ is upper semicontinuous on the compact set $\mathcal{Z}$, and therefore reaches its maximum at some $Q_t\in\mathcal{Z}$ for each integer $t\ge 1$.

Extract a subsequence $t_k\to\infty$ along which $Q_{t_k}$ converges weakly to some $Q\in\mathcal{Z}$. For any fixed $u>0$, since $D_{t_k}\subseteq D_u$ once $t_k\ge u$,
\[
 \lim_{t\to\infty}\sup_{Q'\in\mathcal{Z}}\PP_{Q'}(D_t)
 =\lim_{k\to\infty}\PP_{Q_{t_k}}(D_{t_k})
 \le\limsup_{k\to\infty}\PP_{Q_{t_k}}(D_u)
 \le\PP_Q(D_u).
\]
Letting $u\to\infty$ and applying~\eqref{eq:equal} gives
\[
 \lim_{t\to\infty}\sup_{Q'\in\mathcal{Z}}\PP_{Q'}(D_t)\le\PP_Q(D_\infty)\le(1-\varepsilon)^n+\varepsilon^n<\alpha.
\]
Hence $\sup_{F\in\mathcal{F}}\PP_F(\mu\notin I_t)\le\alpha$ for all sufficiently large $t$.
\end{proof}

\section{Constants in the examples}\label{app:constants}

\paragraph{Table~\ref{tab:location} and unbounded support.}
The breakdown points in Table~\ref{tab:location} follow from Proposition~\ref{prop:sides}. The trimmed mean of $J_\lambda$ that removes a fraction $\delta$ at each end is positive if and only if $\lambda>\delta$. The median of $(J_{\lambda,1}+J_{\lambda,2})/2$ is positive if and only if $1-(1-\lambda)^2\ge 1/2$, that is, $\lambda\ge 1-2^{-1/2}$. For unbounded support, Theorem~\ref{thm:location}(i) requires only that $\PP\{X\ge T(X)\}\ge\varepsilon$ and $\PP\{X\le T(X)\}\ge\varepsilon$. The trimmed mean lies between the $\delta$ and $1-\delta$ quantiles of $X$. For $m=\mathrm{med}\{(X_1+X_2)/2\}$,
\[
 \frac{1}{2}\le\PP\left(\frac{X_1+X_2}{2}\ge m\right)\le\PP\{\max(X_1,X_2)\ge m\}=1-\{1-\PP(X\ge m)\}^2,
\]
so $\PP(X\ge m)\ge 1-2^{-1/2}$, and symmetrically $\PP(X\le m)\ge 1-2^{-1/2}$.

\paragraph{Single-observation constants.}
For $X\sim N(\mu,\sigma^2)$ with $\mu>M$, the probability
\[
 \PP(|X|\le M)=\Phi\!\left(\frac{\mu+M}{\sigma}\right)-\Phi\!\left(\frac{\mu-M}{\sigma}\right)
\]
is maximized at $\sigma^2=2\mu M/\log\{(\mu+M)/(\mu-M)\}$. The maximum decreases in $\mu/M$ and equals $0.05$ at $\mu/M=9.679$.

A distribution symmetric and unimodal about $\mu$ is a mixture of uniform laws on $[\mu-y,\mu+y]$ ($y\ge 0$, with $y=0$ representing $\delta_\mu$). For $\mu>M$, the mass given to $[-M,M]$ by $\mathrm{Unif}[\mu-y,\mu+y]$ is $0$ for $y\le\mu-M$, increases to $M/(M+\mu)$ at $y=\mu+M$, and equals $M/y$ for $y>\mu+M$. Hence $\PP(|X|\le M)\le M/(M+\mu)$, which exceeds $0.05$ if and only if $\mu<19M$.

\paragraph{Non-negative populations with bounded coefficient of variation.}
For $\mu>M$, set $\tau=1-M/\mu$. The two-point law
\[
 \frac{c^2}{c^2+\tau^2}\,\delta_M + \frac{\tau^2}{c^2+\tau^2}\,\delta_{\mu(1+c^2/\tau)}
\]
has mean $\mu$ and coefficient of variation $c$, so equality holds in the one-sided Chebyshev inequality. For $c=1$ and $n=5$, we have $c^2/(c^2+\tau^2)>0.05^{1/5}$ if and only if $\tau<0.9058$, i.e., $\mu<10.62M$.

\paragraph{Asymptotic sample-size approximations.}
The smallest integer $n$ with $(1-\varepsilon)^n\le\alpha$ is
\[
 n=\left\lceil\frac{\log(1/\alpha)}{-\log(1-\varepsilon)}\right\rceil,
 \qquad
 -\frac{1}{\log(1-\varepsilon)}=\frac{1}{\varepsilon}-\frac{1}{2}+O(\varepsilon).
\]
With $\log(1/0.05)=2.996$ this yields the rule-of-three approximation. For $r=4$, $\varepsilon(1-\varepsilon)=(\kappa+3)^{-1}$ gives $\varepsilon^{-1}=\kappa+2-\varepsilon/(1-\varepsilon)$, and hence $3(\kappa+3/2)$. For general $r>2$, $\kappa_r(\lambda)\lambda^{r/2-1}\to 1$ as $\lambda\downarrow 0$, so $\varepsilon\kappa^{2/(r-2)}\to 1$ as $\kappa\to\infty$. For a log-normal variable with unit log-variance, the kurtosis is $e^4+2e^3+3e^2-3=113.9$.

\paragraph{Explicit bounds and critical value for $\kappa=9$.}
When $\EE(|X-\mu|^r)\le\kappa\sigma^r$ and $(1-\varepsilon)^n<\alpha$,~\eqref{eq:explicit} with $p=\alpha^{1/n}$ and $q=1-p$ yields $h(M)\le bM$ in~\eqref{eq:region}, where
\[
 b=p\left(\frac{w_0}{pw_0-q}\right)^{1/2},\qquad g_p(w_0)=\kappa.
\]
Hence $|\mu|\le b\max_i|X_i|$ is valid. For $r=4$, $w_0=1-\{(\kappa-1)q/p\}^{1/2}$, which at $\kappa=9$ and $\alpha=0.05$ gives $b=2.563$ ($n=32$), $1.212$ ($n=40$) and $1.090$ ($n=50$).

To see that the $t$-interval needs $t>10$ at $n=32$, consider $F=0.089\,\delta_{24}+0.4555\,\delta_{-1}+0.4555\,\delta_1$, which has mean $2.136$ and kurtosis $8.991$. With probability $0.911^{32}=0.0507$, all $32$ observations lie in $\{-1,1\}$. On this event $\bar X^2+31S^2/32=1$, and Cauchy--Schwarz gives
\[
 \bar X+\frac{tS}{32^{1/2}}
 =\bar X+\frac{t}{31^{1/2}}\left(\frac{31S^2}{32}\right)^{1/2}
 \le\left(1+\frac{t^2}{31}\right)^{1/2},
\]
which equals $2.056<2.136$ when $t=10$.

\section*{Declaration of AI use}

During the preparation of this work, the authors used ChatGPT and Claude to explore proof strategies, and improve the clarity of content delivery. After using these tools, the author reviewed and edited the content as necessary and take full responsibility for the content of the publication.

\bibliographystyle{plainnat}
\bibliography{references}
\end{document}